\documentclass[aps,twocolumn,floats,prx]{revtex4}
\usepackage{graphics,graphicx,epsfig}
\usepackage{amssymb,color}
\usepackage{amsmath}
\usepackage{epsf,epstopdf,wrapfig}
\usepackage{amsmath,textgreek,bm}
\usepackage{hyperref}
\usepackage{frcursive}

\usepackage[utf8]{inputenc}
\usepackage[T1]{fontenc}

\usepackage{marginnote}
\usepackage{mathtools}

\newcommand{\EE}{\mathbb{E}}

\newcommand{\Linf}{L_\infty}

\begin{document}

\title{Correlation structures in English through the lens of large language models}

\author{Colin Scheibner}
\thanks{These authors contributed equally to this work.}
\affiliation{Joseph Henry Laboratories of Physics, Princeton University, Princeton, NJ 08544, USA}
\email{cs5096@princeton.edu \\ lindsay.smith@princeton.edu \\ wbialek@princeton.edu}
\affiliation{Princeton Center for Theoretical Science, Princeton University, Princeton, NJ 08544, USA}
\author{Lindsay M. Smith}
\thanks{These authors contributed equally to this work.}
\affiliation{Joseph Henry Laboratories of Physics, Princeton University, Princeton, NJ 08544, USA}
\affiliation{Initiative for the Theoretical Sciences, The CUNY Graduate Center, 365 Fifth Avenue, New York, NY 10016, USA}
\author{William Bialek}
\affiliation{Joseph Henry Laboratories of Physics, Princeton University, Princeton, NJ 08544, USA}
\affiliation{Lewis--Sigler Institute for Integrative Genomics, Princeton University, Princeton, NJ 08544, USA}
\affiliation{Initiative for the Theoretical Sciences, The CUNY Graduate Center, 365 Fifth Avenue, New York, NY 10016, USA}

\begin{abstract}
The conditional entropy of a character given the $N$ characters that precede it is a classical probe of the statistical structure of language, and its dependence on $N$ discriminates among qualitatively different classes of models. We use large language models (LLMs) as instruments to bound this conditional entropy for English texts out to $N\sim 10^4$ characters, and we complement these model-based bounds with direct, model-independent estimates of the mutual information between characters.  
For most corpora of text, we find that the model code length $L(N)$, an upper bound on the conditional entropy, agrees well with a power-law-plus-floor decay, where the exponent of the power law resides in the range $0.5 < \gamma < 1.0$  and the asymptotic entropy rate $L_\infty$ is genre dependent. 
A series of controls, including shuffled and stitched texts, fixed-target truncation, variation of position within documents, and synthetic text of known entropy, demonstrate that the contextual information giving rise to decreasing $L(N)$ can be removed and distorted. 
We also characterize how these features emerge over training and how the full distribution of code lengths develops a near-certain component at long contexts.
\end{abstract}

\maketitle

\section{Introduction}
\label{sec:intro}

Natural language straddles the quantitative and the qualitative. 
It is the product of minds and bodies,
and its present form emerged from a history that is at once biological, social, and artistic. It is also the substrate of reasoning, and it is learnable: children acquire it from a finite stream of examples, and so now do machines. What features of language can be captured by statistical models, and, if so, of what kind, has long been a question of both scientific and practical interest. The answer affects how language is learned, constrains the cognitive machinery that produces it, and influences why some artificial architectures succeed in modeling it.

Crucially, language is predictable. Given an unfinished thought, we can often guess the next character, word fragment, or word. Shannon made this precise \citep{Shannon_1948, Shannon_1951}: He asked how much uncertainty remains about the next character of English text given the previous $N$ characters, formalized by the conditional entropy $S(N)$. Using human subjects playing a guessing game, he bounded $S(N)$ out to $N=100$. Asking subjects to bet rather than guess gives tighter bounds \cite{Cover+King_1978}.

How $S(N)$ approaches its limit as $N\rightarrow\infty$ in natural language is important, as different classes of language models make different predictions of this behavior.
Writing
\begin{equation}
S(N) = g(N) + S_\infty, \qquad g(N\rightarrow\infty)=0,
\label{eq:taxonomy}
\end{equation}
where $S_\infty$ is the entropy rate, the form of $g$ distinguishes among minimal models of language. A finite-state hidden Markov model, or more generally any process with a finite correlation length, gives an exponential approach, $g\sim e^{-N/\xi}$. A latent-variable model with a finite number of parameters that must be inferred from the text gives $g\sim 1/N$, while a decay $g\sim N^{-\gamma}$ with $\gamma<1$ requires the effective number of hidden degrees of freedom to grow with the length of the text \citep{Bialek+al_2001}, and this happens in hierarchical or tree-like grammars \citep{Debowksi_2011, DeGuili_2019a, DeGuili_2019b}. Hilberg argued that Shannon's data are consistent with $\gamma=1/2$ and $S_\infty=0$, so that the entropy of long texts would be sub-extensive \citep{Hilberg_1990, Ebeling+Nicolis_1992, Debowksi_2011}. Related evidence for scale-free structure includes slowly decaying correlations between characters \cite{Ebeling+Poschel_1994, lin_critical_2017} and the sublinear growth of vocabulary with text length \citep{heaps1978information, herdan1960type}.

Deciding among these possibilities has been limited by the instruments available. Human predictors are powerful but have limited attention, and raise questions of reproducibility. Explicit Markov models and universal compression algorithms cannot exploit structure over long distances without enormous amounts of data \cite{Brown1982estimate, Takahira2016entropy}. Large language models (LLMs) provide a new paradigm for experiments at large context lengths. They return a full conditional distribution of the next token given thousands of preceding tokens, so they can play Shannon's guessing game out to $N\sim 10^4$ characters or beyond. The code length they assign to real text is a rigorous upper bound on the conditional entropy of the source. And the community that built them has assembled corpora large enough to measure correlations directly over comparable distances.

In a companion Letter \citep{scheibner2025large}, we reported that the code lengths assigned by several well-trained LLMs agree with one another and continue to decrease beyond $N=10^3$ characters, that mutual information between characters extends over thousands of characters, and that the distribution of code lengths develops a near-certain component at large $N$. Here we provide additional methodological details and controls for our study. Section~\ref{sec:background} reviews the theoretical background relating code length and model conditional entropies. Sections~\ref{sec:measure_and_fit}--\ref{sec:distributions} describe the corpora, models and estimation procedures. Sections~\ref{sec:translational}--\ref{sec:MI} present the results, and Sec.~\ref{sec:discussion} discusses which classes of models remain viable.

\section{Code lengths across models and genres}
\label{sec:codelength}

\subsection{Theoretical background}
\label{sec:background}

Text is a sequence of characters, and LLMs group these characters into tokens,\begin{equation}
(t_1,\, t_2 ,\, \cdots ,\, t_K) \equiv t_{1 \cdots K}. 
\end{equation}
We assume that these sequences are drawn from some underlying  true distribution $Q$.  Given  $t_{1 \cdots K}$, an LLM with parameters $\theta$ returns a conditional distribution over the next token, $P_\theta(t_{K+1} \mid t_{1 \cdots K})$.   When signals are drawn from a probability distribution $P$ we can encode or represent these signals with symbols that have a code length $\ell = -\log_2 P$, and we measure this in bits, hence $\log_2$ \cite{Shannon_1948}.

The output of an LLM thus defines a code for the text, and the code length of the $(K+1)$th token is
\begin{equation}
\ell(t_{K+1}; t_{1 \cdots K}) = - \log_2 P_\theta (t_{K+1} \mid t_{1 \cdots K}),
\label{eq:ell}
\end{equation}
known in machine learning and psycholinguistics as the surprisal. Its mean,
\begin{equation}
L(K) = \EE_{t_{1 \cdots K+1} \sim Q} \left[ \ell(t_{K+1}; t_{1 \cdots K}) \right],
\label{eq:L}
\end{equation}
is estimated by averaging over samples from the corpus, and is related to the perplexity as $\mathrm{PPL}(K) = 2^{L(K)}$~\citep{pachocki2026perplexity, kaplan2026measuring}.  The mean code length decomposes as
\begin{equation}
L(K) = S_\mathrm{cond}^\mathrm{true} (K) + \mathcal{E}(K),
\label{eq:decomp}
\end{equation}
where
\begin{equation}
S_\mathrm{cond}^\mathrm{true} (K) = -\EE_{t_{1 \cdots K+1} \sim Q} \log_2 Q(t_{K+1} \mid t_{1 \cdots K})
\end{equation}
is the conditional entropy of the true distribution with prefix length $K$, and
\begin{align}
\mathcal{E} (K) &= \EE_{t_{1 \cdots K+1} \sim Q} \log_2 \frac{Q( t_{K+1}\mid t_{1 \cdots K})}{P_\theta (t_{K+1} \mid t_{1 \cdots K})} \nonumber \\
&= \EE_{t_{1 \cdots K} \sim Q} \left\{ D_\mathrm{KL} [ Q(\cdot \mid t_{1 \cdots K}) \,||\, P_\theta(\cdot \mid t_{1 \cdots K}) ] \right\}
\label{eq:E}
\end{align}
is the Kullback--Leibler divergence between the true and model conditional distributions, averaged over prefixes drawn from real texts. Because $\mathcal{E} \ge 0$, $L(K)$ is, up to sampling noise, a rigorous upper bound on $S_\mathrm{cond}^\mathrm{true}(K)$. Pre-training minimizes the cross entropy loss 
\begin{equation}
 \mathcal{L} = \sum_{K=1}^{K_\mathrm{train}} L(K),  \label{eq:cel}
\end{equation}
or equivalently $\sum_{K=1}^{K_\mathrm{train}} \mathcal{E}(K)$, where $K_\mathrm{train}$ is the training context length. To make claims about language, one is ideally interested in   $S_\mathrm{cond}^\mathrm{true}(K)$; disentangling this from potential $K$ dependence of $\mathcal{E}(K)$ is a question we revisit below. 

As an additional probe we also consider the entropy of the model's own conditional distribution,
\begin{equation}
s(t_{1\cdots K}) = - \sum_t P_\theta(t |t_{1\cdots K})\log_2 P_\theta(t|t_{1\cdots K}),
\label{eq:s}
\end{equation}
which measures the model's uncertainty about the next token independent of which token actually occurs, and we consider its mean $S_\mathrm{cond}^\mathrm{model}(K) = \EE_{t_{1\cdots K} \sim Q} [s(t_{1\cdots K})]$. 
Unlike $L$, $S_\mathrm{cond}^\mathrm{model}$ is not a bound on anything. The difference is
\begin{align}
&L - S_\mathrm{cond}^\mathrm{model} = \label{eq:Delta} \\ 
&\EE_{t_{1\cdots K}\sim Q}\sum_{t}\left[P_\theta(t|t_{1\cdots K}) - Q(t|t_{1\cdots K})\right]\log_2 P_\theta(t|t_{1\cdots K}),\nonumber 
\end{align}
which has no definite sign. It vanishes if $P_\theta = Q$, but the converse fails.  Consider a maximum entropy model, 
\begin{equation}
P_\theta^{\rm ME}(x) = Z_\theta^{-1}\exp\left[\sum_{i=1}^M \theta_i f_i(x)\right],
\end{equation}
with parameters chosen so that 
\begin{equation}
\EE_{P_\theta^{\rm ME}} f_i = \EE_Q f_i
\end{equation} 
for all $i$ \cite{meshulam+bialek_2025}. 
Substituting into Eq.~(\ref{eq:Delta}) gives 
\begin{equation}
L-S_\mathrm{cond}^\mathrm{model} = {1\over {\ln 2}}\sum_i \theta_i (\EE_{P_\theta^{\rm ME}} f_i - \EE_Q f_i) = 0,
\end{equation}
regardless of how many features are included and hence of how good the model is. Agreement between $L$ and $S_\mathrm{cond}^\mathrm{model}$ is therefore a statement about calibration, not about accuracy. A model with $S_\mathrm{cond}^\mathrm{model} < L$ is systematically overconfident. We return to this when we examine the effects of post-training in Sec.~\ref{sec:training}.

\subsection{Measuring code length from data and fitting functional forms}
\label{sec:measure_and_fit}

\begin{figure}[tbp]
    \centering
    \includegraphics[width=0.9\columnwidth]{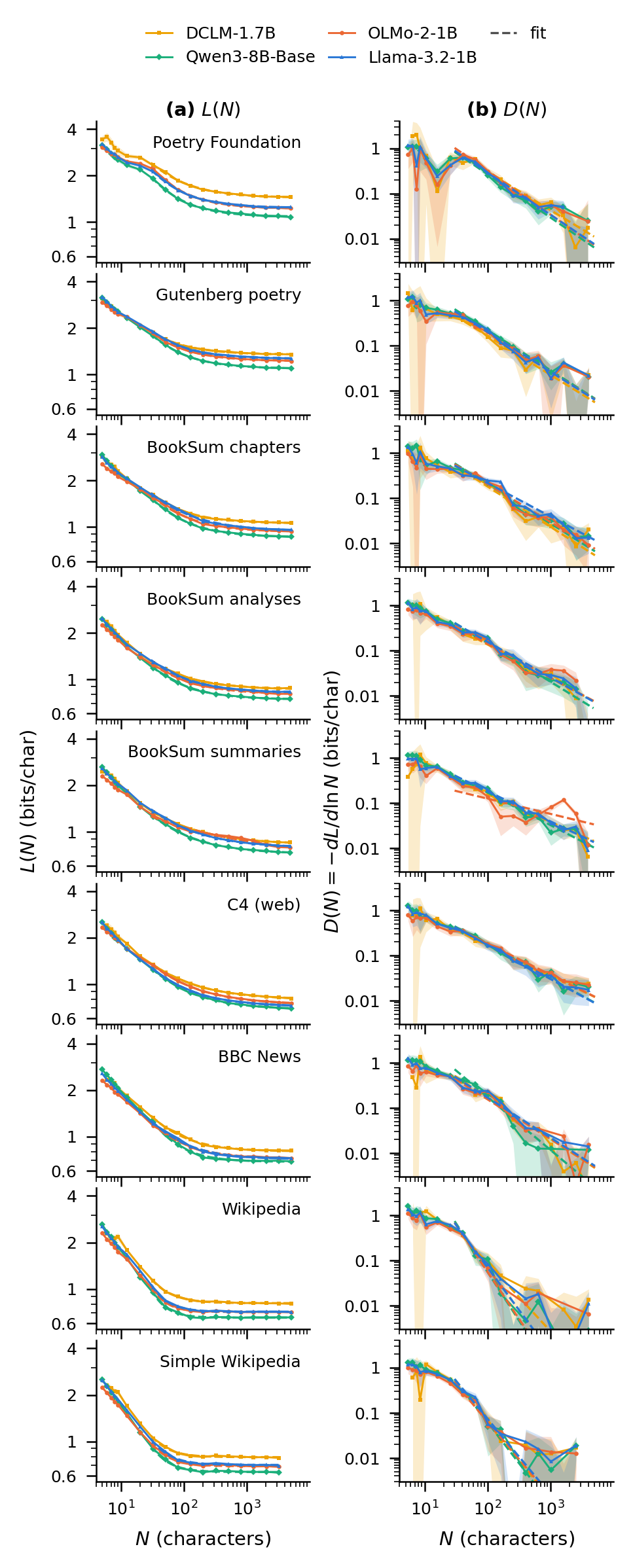}
    \caption{ {\bf Code length across model and genre.}~The mean code length $L(N)$ (Eq.~\ref{eq:L}) (a) and its logarithmic derivative $D(N)= - d L(N)/ d \ln N$ (b) as a function of context length $N$ across 4 models and 9 text corpora. Each marker represents the mean over $2000$ strings over logarithmically spaced bins, and shaded bands represent 95\% confidence intervals over 200 bootstrap replicates. Dashed lines represent fits to the power-law-plus-floor form in Eq.~(\ref{eq:fitpow}). Notably, article formats (English Wikipedia, Simple English Wikipedia, and BBC News) show deviation from the power-law-plus-floor form, as discussed in Sections~\ref{sec:measure_and_fit} and \ref{sec:translational}. 
    }
    \label{fig:all_genres_shared_plot}
\end{figure}

In Figure~\ref{fig:all_genres_shared_plot}, we plot the code length $L$ as a function of context length for three open source LLMs (OLMo-2-1B, Llama-3.2-1B, Qwen3-8B-Base) and a 1.7B parameter model we trained ourselves (DCLM-1.7B) across nine different corpora of text.  Each of these models is a pre-trained LLM, meaning that it had been trained to minimize cross-entropy loss [Eq.~(\ref{eq:cel})] on a training set of data, or distilled from a larger model trained on cross-entropy loss,  without undergoing post-training such as instruction fine tuning or reinforcement learning. 
See Section~\ref{sec:training} for the effects of post-training and Appendix~\ref{sec:modcorp} for more details on the models and corpora.

Each model uses a different tokenizer to convert a string of $N$ characters into a string of $K$ tokens, where $K$ differs among models; see  Table~\ref{tab:KtoN} for the ratio $N/K$ across models and corpora. To compare across models, we measure context length in terms of \textit{characters} rather than \textit{tokens}. To do this, we evaluate each model on a string of text to obtain the code length $\ell(t_{K+1}; t_{1\dots K}) $ for each token, then divide the code length equally among the characters comprising token $t_{K+1}$ to obtain a nominal code length per character. In Figure~\ref{fig:all_genres_shared_plot} we compute the code length per character across 2000 strings per corpus (limited by the size of the corpus, see Appendix~\ref{sec:corpora}). We average the code length across strings to obtain $L(N)$, where $N$ assumes integer values for $N \le 10$, and we bin logarithmically for $N>10$ with five points per decade. 
We only plot $L(N)$ for $N> 4$ characters in order that on average at least one token be provided. Shaded bands are 95\% confidence intervals of 200 bootstrap resamples of the strings. 

From statistical physics we know that there is a deep distinction between systems with finite but long correlation lengths and those in which correlations truly are scale free \cite{sethna_2006}, and this has parallels in the dependence of entropy on sequence length \cite{Bialek+al_2001}.
The taxonomy of Eq.~(\ref{eq:taxonomy}) suggests two reference forms with three parameters each:
\begin{align}
L_{\rm pow}(N) &= A N^{-\gamma} + \Linf, \label{eq:fitpow}\\
L_{\rm exp}(N) &= A e^{-N/\xi} + \Linf, \label{eq:fitexp}
\end{align}
The Hilberg conjecture corresponds to $\gamma =1/2$ and $L_\infty = 0$ \cite{Hilberg_1990}. A convenient nonparametric means of distinguishing these two functional forms is to take a logarithmic derivative:  
\begin{equation}
D(N) \equiv -\frac{dL}{d\ln N} =
\begin{cases}
\gamma A\, N^{-\gamma} & \text{power law,}\\
A\,(N/\xi)\, e^{-N/\xi} & \text{exponential.}
\end{cases}
\label{eq:D}
\end{equation}
Notably, a power law would appear as a line with slope $-\gamma$ on a log-log plot, whereas an exponential would curve downward. In Fig.~\ref{fig:all_genres_shared_plot}b, we plot $D(N)$ on log-log axes, computed via simple centered difference on the data in Fig.~\ref{fig:all_genres_shared_plot}a. We see that $D(N)$ in general is more consistent than $L(N)$ across models, and the results favor a power law rather than an exponential decay. 

\begin{figure}[b]
    \centering
    \includegraphics[width=\columnwidth]{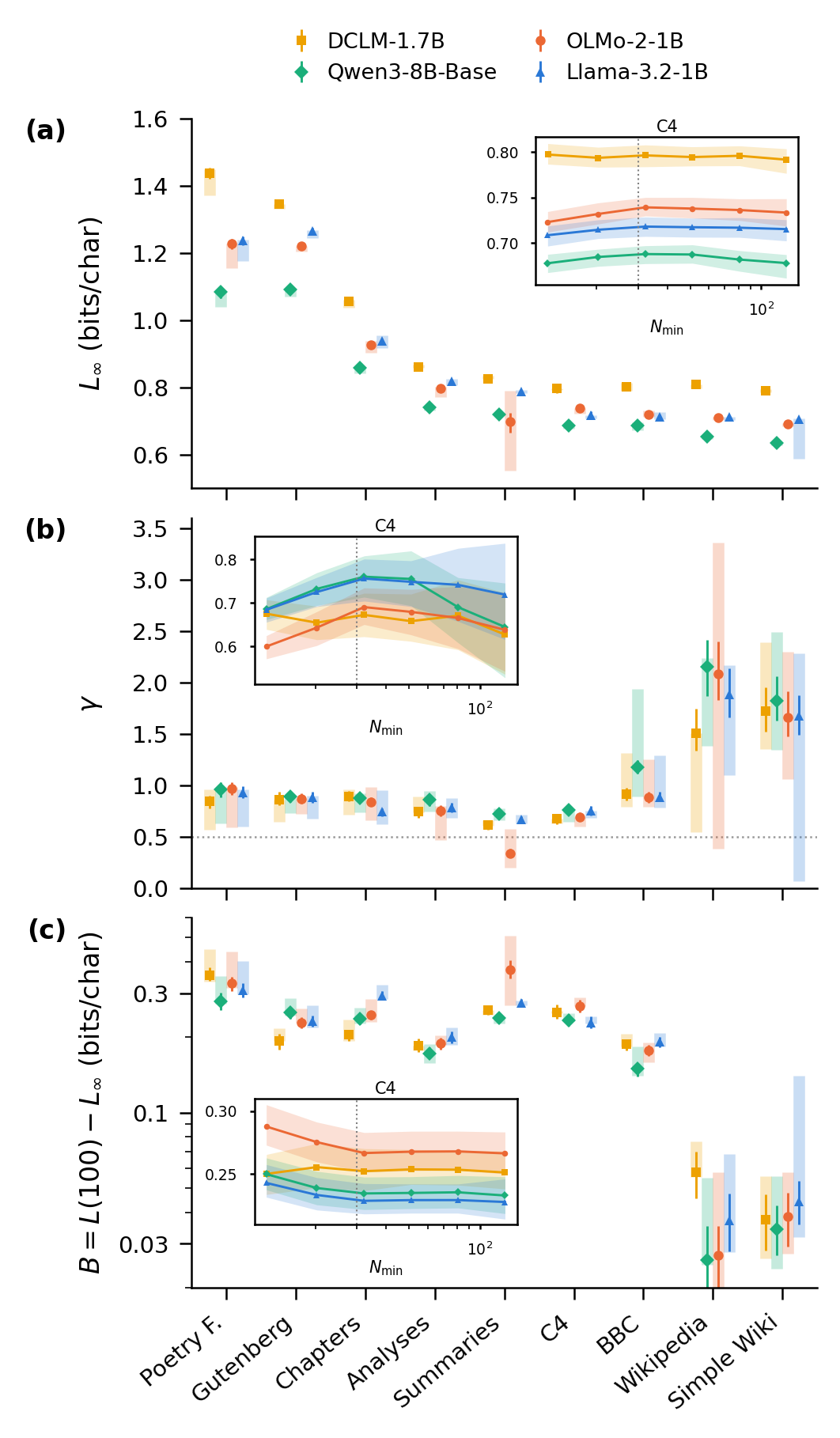}
    \caption{ {\bf Quantifying power-law decay.} The code length $L(N)$ curves (Eq.~\ref{eq:L}) in Fig.~\ref{fig:all_genres_shared_plot}a are fit to power-law-plus-floor decay $L_\mathrm{pow}$, expressed as $L(N) = B \, (N/100)^{-\gamma} + L_\infty $ for reduced correlation among the parameters. The fits are performed on $N \ge N_\mathrm{min}$. The shaded bands represent the intervals of the best fit values as $N_\mathrm{min}$ is swept between $12$ and $128$. Markers represent the best fit for $N_\mathrm{min} = 32$, and error bars represent 95\% confidence intervals over 200 bootstrap replicates. Insets represent variation in fitting parameters with $N_\mathrm{min}$ on C4 data, with markers denoting mean and shaded bands representing $95\%$ confidence over bootstrap replicates.  
    }
    \label{fig:parameter_fits}
\end{figure}

To compare genres quantitatively, we fit the power-law-plus-floor form 
 in Eq.~(\ref{eq:fitpow}) to the data in  Fig.~\ref{fig:all_genres_shared_plot}a. We perform least squares regression on $\ln L$ over all data points for $N \ge N_{\rm min}$, sweeping $N_\mathrm{min}$ from 12 to 128.
The best fit is plotted in Fig.~\ref{fig:all_genres_shared_plot} for each model and genre (dashed lines), with $N_\mathrm{min} = 32$, which is roughly the length of a brief sentence or clause. 
Fig.~\ref{fig:parameter_fits}  shows parameters of these fits across models and genres. The shaded bands represents the spread in best fit over the sweep in $N_\mathrm{min}$, the marker represents the best fit for $N_\mathrm{min}=32$, and the error bars represent 95\% confidence intervals over the 200 bootstraps. As expected, there are systematic differences among models in the estimate of $L_\infty$, with our in-house model having the highest value of $L_\infty$ across genres; this reflects resources spent training the models. Nonetheless, the deviation across genres is larger than the deviations across models.  We find that $L_\infty$ is well above $0$ regardless of genre or model, defying the Hilberg conjecture of $L_\infty =0$. In contrast, the exponent $\gamma$ is remarkably consistent across models, despite the differences in $L_\infty$. We find that best-fit $\gamma \approx 0.61 -0.96$ for $N_\mathrm{min} =32$ for the genres well approximated by the power-law-plus-floor, residing clearly above the Hilberg conjecture $\gamma =1/2$. We will revisit the anomalously high values of $\gamma$ for Wikipedia text when we discuss translational invariance in Section~\ref{sec:translational}; indeed, these large $\gamma$ values appear to be related to evaluating on the opening of Wikipedia articles, which are highly structured.

\subsection{Is it the text or the model?}
\label{sec:controls}

\begin{figure*}[t]
    \centering
    \includegraphics[width=0.75\textwidth]{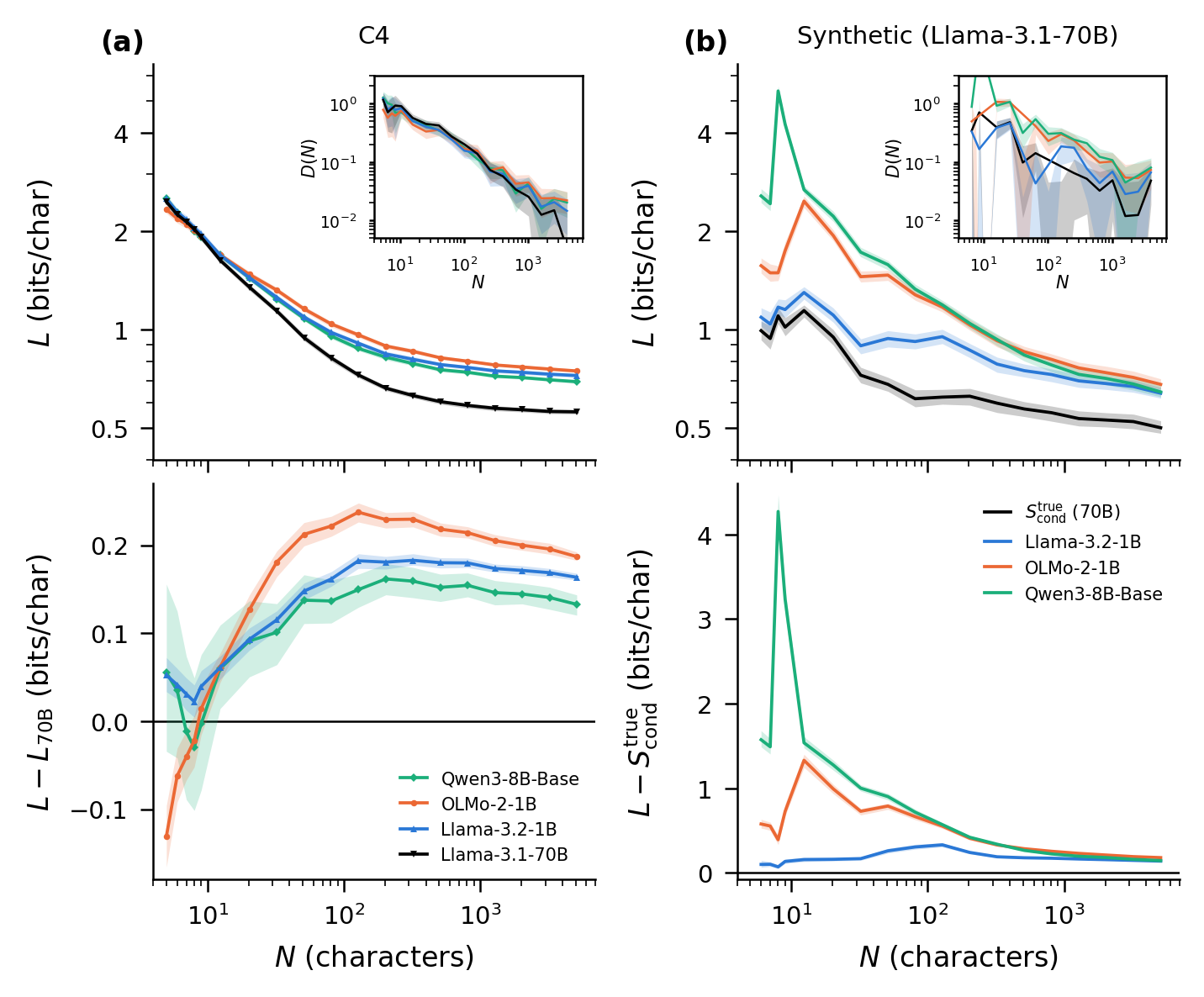}
    \caption{ {\bf Comparison across model size to estimate $\mathcal{E}(N)$  (Eq.~\ref{eq:E}).}~(a) (top) The code length $L(N)$ on C4 data across three 1-8B parameter models (same data as in Fig.~\ref{fig:all_genres_shared_plot}a) and a 70B parameter model (Llama-3.1-70B). (bottom) The difference between the smaller models and the 70B parameter model on C4 data. 
    (b) (top) The true entropy $S_\mathrm{cond}^\mathrm{true}(N)$ averaged over 1000 synthetic strings generated by Llama-3.1-70B (black), and the code length of the synthetic strings evaluated by three smaller models. Insets show $D(N)$ (Eq.~\ref{eq:D}) for each curve. (bottom) The difference between the code length of the smaller models and the ground truth entropy of the synthetic text. All panels: Shaded bands represent 95\% confidence intervals over 200 bootstrap samples.}
    \label{fig:control}
\end{figure*}

Equation~(\ref{eq:decomp}) emphasizes that the code length  $L(N)$ can be broken into two pieces, each of which depends on $N$. This raises the question of which features of the decay of $L(N)$ are due to intrinsic structure of English, corresponding to $S_\mathrm{cond}^\mathrm{true}(N)$, and which are due to the mismatch between model and corpus, $\mathcal{E}(N)$. To address this, we perform additional select calculations with a much larger 70B  model (Llama-3.1-70B), treating it as a closer approximation to ground truth. We perform two experiments, shown in Fig.~\ref{fig:control}. First, we use the 70B model to compute the code length $L_\mathrm{70B}$ over C4 data (panel a; top) and compare it to the open source 1-8B parameter models (panel a; bottom). The code length $L_\mathrm{70B}(N)$ continues to agree reasonably with a power-law-plus-floor decay (see $D(N)$ in inset to upper panel), but with a slightly higher exponent $\gamma = 0.89 \pm 0.05$. Accordingly, the difference $L(N) - L_\mathrm{70B}(N)$ in code length between the 1-8B parameter models and the 70B-parameter model is non-monotonic. 

As a second reference point, we use the 70B-parameter model to autoregressively generate 1000 unprompted strings of 4096 tokens in length (Fig.~\ref{fig:control}b). We sample at a soft-max temperature of $T=0.95$, which we find minimizes word salad at high temperatures and repetitive loops at lower temperatures. From the autoregressive generation, we can directly compute the ground truth entropy $S_\mathrm{cond}^\mathrm{true}(N)$. We then compute the code length on these strings with the 1-8B parameter models. We note a large spike in the first 10 characters; this is due to the fact that a sizable fraction (38\%) of the strings generated by Llama-3.1-70B start with the string ``Question:''. 
While noisier than natural text, we find the code length $L(N)$ on the synthetic text also roughly follows power-law-plus-floor decay. We comment that $L(N)$ for Llama-3.2-1B has a lower code length and qualitatively different shape than OLMo-2-1B and Qwen3-8B-Base, which is potentially attributable to the fact that Llama-3.2-1B was partially trained on logits from Llama-3.1-70B. 

It is perhaps not surprising that models which are $\sim 10\times$ larger provide more efficient encoding of natural language, especially when we look to predict the character at the end of longer and longer strings.  It seems significant that the encoding of synthetic texts is less ``lawful'' than the encoding of natural texts, as seen in comparing the insets to Figs.~\ref{fig:control}a and b.  All models agree on the power-law decay of code length in natural texts, while smaller models give less consistent results when applied to sequences generated by the larger model.  This tells us that the power laws we see are not coming from the models alone, but reflect underlying structure in language itself.

\begin{figure*}[tbp]
    \centering
    \includegraphics[width=0.8\textwidth]{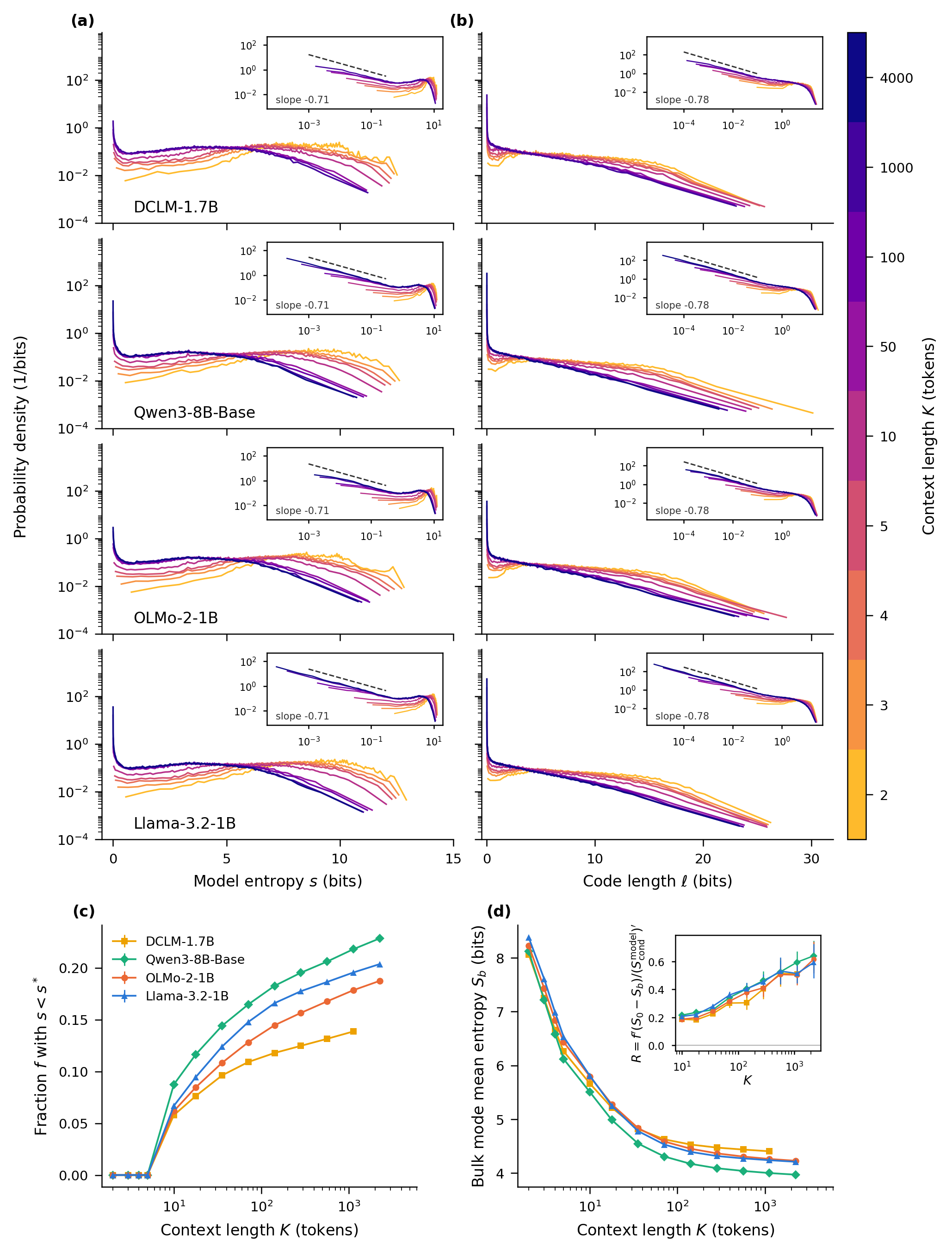}
    \caption{ {\bf Distribution of model entropy and code length.} (a-b) Histograms of the model entropy $s$ (Eq.~\ref{eq:s})  and the model code length $\ell$ (Eq.~\ref{eq:ell}). The color indicates the number of tokens in the context. Inset: log-log axes, with dashed lines representing $p(s) \propto s^{-0.71} $ and $p(\ell) \propto \ell^{-0.78} $. These values were determined by fitting the slope to the tail of the Llama-3.2-1B model, and kept constant to compare across models. (c) The fraction $f$ of tokens in the near-zero pile-up mode as a function of context length, defined as $s < s^*$, where $s^*$ is a threshold determined by the median location of the local minimum of $p(s; K)$ over all $K$ for which a local minimum exists (approximately 1 bit across models). We set $f=0$ for all $K$ in which no local minimum is detected. (d) The mean of $s$ over tokens with $s > s^*$, denoted $S_b$, as a function of context length. The inset shows the fraction of the change of mean entropy from redistribution of mass between the bulk and zero modes. 
    Error bars in (c-d) correspond to 95\% confidence intervals over 200 bootstrap resamples.}
    \label{fig:distributions}
\end{figure*}

\subsection{Distributions of code length and model entropy}
\label{sec:distributions}

\begin{figure*}[t]
    \centering
    \includegraphics[width=0.9\textwidth]{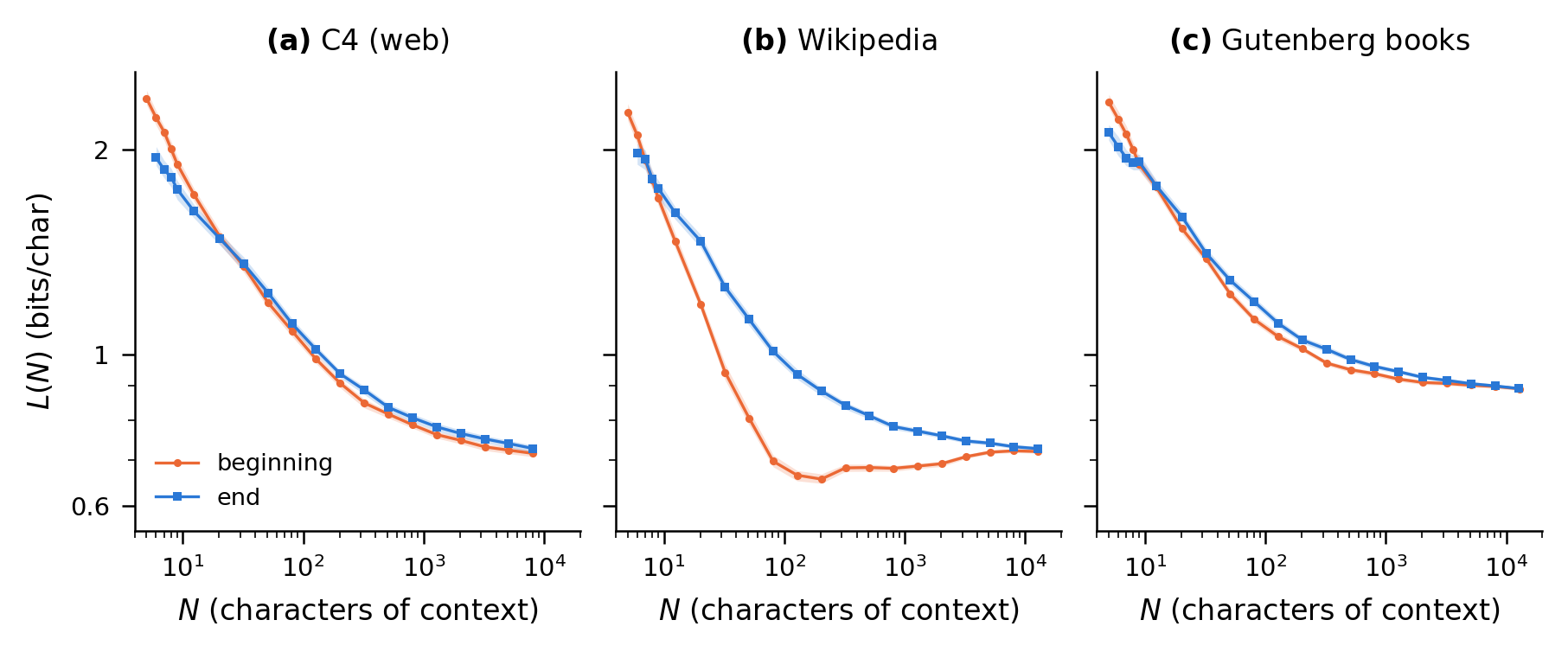}
    \caption{{\bf Comparing the beginning and end of documents.} The code length $L(N)$ computed on the beginning versus end of documents from the C4 corpus, English Wikipedia, and Gutenberg books. Documents are filtered to be sufficiently long such that the beginning and end are disjoint (see text for full details). In this figure, the model used is OLMo-2-1B. C4 has 1937 documents; Wikipedia has 1739 documents, and Gutenberg books has 2000 documents. Shaded bands represent 95\% confidence intervals over 200 bootstrap samples. 
    }
    \label{fig:translational}
\end{figure*}

One advantage of using LLMs over human participants to estimate the conditional entropy of English is that the models allow us to access not just the mean, but also the distribution of code lengths and model conditional entropies over prefixes. Figure~\ref{fig:distributions}a-b shows the evolution of these distributions with  context length for four different models evaluated on the C4 dataset.  
In all the models we tested, after about three tokens of context the distribution of model entropy $s$ becomes bimodal, featuring a broad finite entropy mode, and a near-zero entropy pile-up, indicating a near certainty in next-token prediction for a subset of prefixes. Visualizing on log-log axes (insets) suggests that the code length and model conditional entropy densities diverge as a power law as the context length increases. 
The Llama-3.2-1B model gives the cleanest power-law divergence, for which we fit $p(s) \propto s^{-0.71}$ and $p(\ell) \propto \ell^{-0.78}$. These exponents agree well across models (dashed line),  suggesting that the underlying origin is linguistic or a shared feature of the models' architectures.

For $K \gtrsim 10$, the average model entropy $S_\mathrm{cond}^\mathrm{model}(K)$ agrees well with the average code length $L(K)$ (see Fig.~A1 in \cite{scheibner2025large}).  
One can ask how much of the decrease in $S_\mathrm{cond}^\mathrm{model}(K)$ (or $L(K)$ for sufficiently large $K$) comes from an increasing fraction of near certain tokens, and how much comes from a decrease in the average entropy of the higher-entropy tokens. To address this, we decompose the average model entropy as:
\begin{align}
S_\mathrm{cond}^\mathrm{model}(K) = f(K)  \, S_0(K) + \left[1-f(K) \right] S_b(K),
\end{align}
where $f(K)$ is the fraction of tokens with conditional entropy below a cutoff $s^*$, $S_0(K)$ is the average conditional entropy of those tokens, and $S_b(K)$ is the average conditional entropy of the remaining tokens. For simplicity, we use a $K$-independent $s^*$ for each model ($s^*=0.875$ bits for DCLM-1.7B, and $s^*=1.025$ bits for Qwen3-8B-Base, OLMo-2-1B, and Llama-3.2-1B), determined by the median location of the minimum of $p(s; K)$ over all $K$ for which the local minimum exists. In Fig.~\ref{fig:distributions}c, we plot $f(K)$ across all models, and in Fig.~\ref{fig:distributions}d, we show $S_b(K)$. For sufficiently large $K$, we can approximate the derivatives of $S_\mathrm{cond}^\mathrm{model}(K)$ and $f(K)$, allowing us to quantify the fraction of the change in $S_\mathrm{cond}^\mathrm{model}(K)$ attributed to the increased fraction of near-zero tokens: 
\begin{align}
    R(K)= \frac{  \left[S_0(K) - S_b(K)  \right]df/dK}{dS_\mathrm{cond}^\mathrm{model}/dK}.
\end{align}
The inset of Fig.~\ref{fig:distributions}d shows that both the motion of the bulk mode and the increasing fraction of near-zero tokens make substantial contributions to the decrease in $S_\mathrm{cond}^\mathrm{model}(K)$. Interestingly, the models collapse well for $R(K)$, despite systematic differences in $f$ and $S_b$.

Because both bulk motion and mode re-balancing contribute to the decay of mean code length $L(K)$ and model conditional entropy $S_\mathrm{cond}^\mathrm{model}(K)$, the power-law behaviors that we see as $s,\ell\rightarrow 0$ seem to be additional effects, neither completely explaining nor explained by the power-law decay that we see in the mean itself.  This behavior arises because some contexts provide extraordinarily unambiguous predictions for the next token ($\ell < 10^{-4}\,{\rm bits}$), and this residual ambiguity itself does not seem to have a characteristic scale.

\section{Translational invariance}
\label{sec:translational}

In most physics problems when we think about entropy as a function of the size of a system we have in mind an object which is at least statistically homogeneous or translation invariant.  Subtleties arise when we export this intuition to time series.   We know that most systems, including text, provide evidence for an arrow of time, but the more serious question is about translational invariance.  When we ask how the code length or entropy of a token depends on the length of the preceding context, does it matter where we are in the text?
How does measuring entropy connect with our intuition that texts have a beginning, a middle, and an end?

\begin{figure*}[t]
    \centering
    \includegraphics[width=\textwidth]{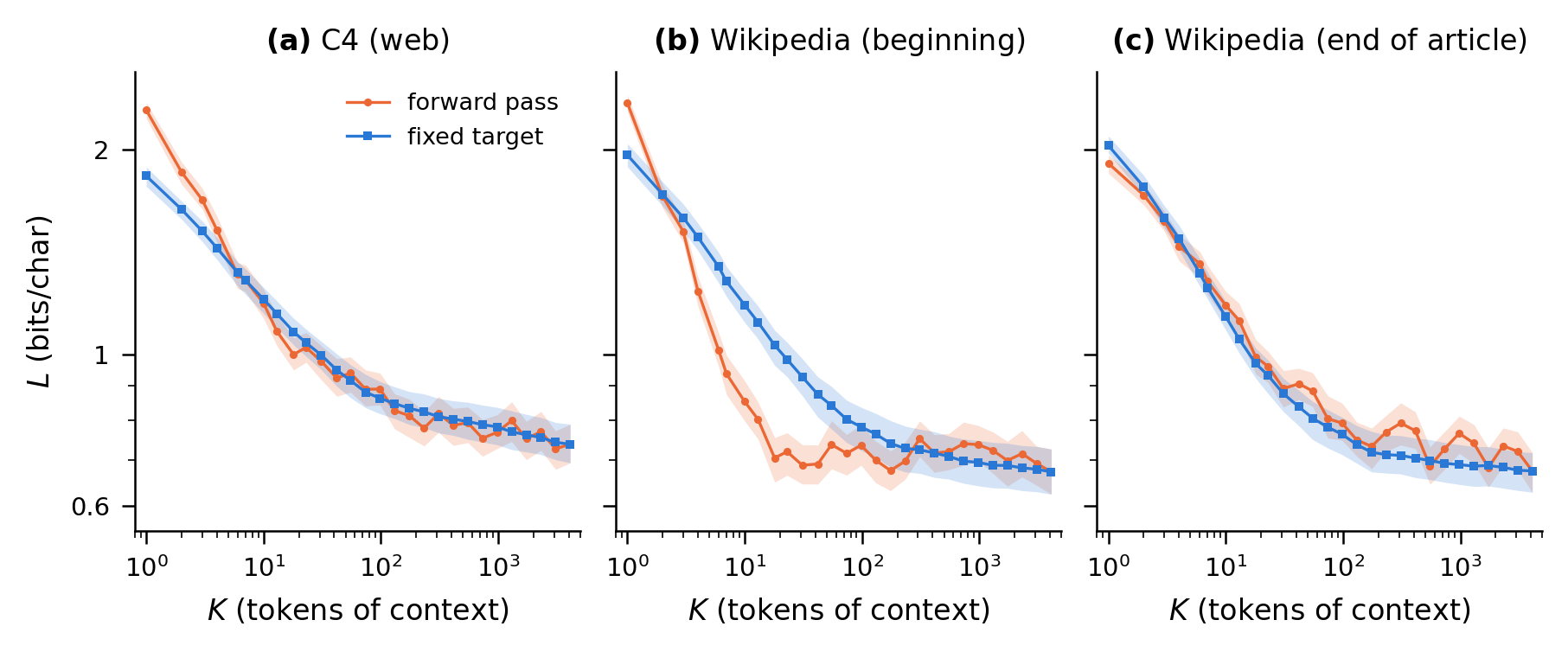}
    \caption{ {\bf Probing broken translational invariance within the context window.} We compute the average code length by either a typical forward pass (orange) or by fixing the target token and performing multiple forward passes with increasing context length 
    (blue).
    In this figure, all results are evaluated using OLMo-2-1B, each curve represents 1000 strings, and shaded bands represent 95\% confidence intervals over 200 bootstrap samples. The blue curves are smoother because they are averaging over curves that are individually smooth (because the target token is fixed).~Unlike in other figures, the orange and the blue curves represent averages over strings at fixed token position, and no averaging across characters within logarithmic bins is performed.
    }
    \label{fig:target_token}
\end{figure*}

Figure~\ref{fig:translational} focuses on three corpora: C4 internet text, Gutenberg books, and English Wikipedia. Recall that C4 represents miscellaneous internet text, with no consistent formatting requirement from document to document. Gutenberg books are homogeneous prose throughout, while certain abstract features of writing---introducing characters or grabbing attention versus concluding a story---may differ from the beginning to the end.  Finally, Wikipedia articles have a clear, systematic outline: an opening paragraph that defines the topic and provides a simple, unified description, followed by more heterogeneous subsequent sections.  We compute $L(N)$ curves starting from the first or final 4096 tokens at the beginning or end of each text sample, i.e., a segment from C4, a book from Gutenberg books, or an article from Wikipedia. For consistency we consider only documents that are at least $4096 \times 2+ 200$ tokens long, and we trim any front and end matter from Wikipedia articles and Gutenberg books. The differences between the beginning and the end of the article for Gutenberg books and C4 are modest. For Wikipedia, in contrast, we find a dramatic difference between the beginning and the end: the beginning has a highly predictable structure in which the code length rapidly decreases, and then monotonically increases, whereas the end closely resembles the code length of C4.

In Figure~\ref{fig:target_token} we examine broken translational symmetry within the context window itself. As a reminder, in a standard forward pass of an LLM, a complete sequence of tokens $t_{1\cdots K}$ is passed in at once, and the logits for tokens $2, \dots, K+1$ are returned in parallel, from which we compute the probabilities $P_\theta(t_{i} | t_{1 \cdots {i-1}} )$ and subsequently the code lengths for $i = 2, \dots, K+1$. While this is computationally efficient, requiring only a single  pass of the model over each string, it has the confounding feature that each target token differs not only by the amount of context provided, but also by its location within the document itself. To examine the size of this effect, we perform a targeted experiment in which we fix the $(K+1)$th target token for each string and perform $\approx 30$ forward passes per string with increasing amounts of context provided: rather than always looking for the next token, we are asking how the prediction of a particular token improves as we look at more of its past.  For C4 and the final portion of English Wikipedia articles, the differences between the standard forward pass and the fixed target token are minimal, with the exception that the fixed target token curves are smoother.  For the opening of Wikipedia articles, we see an echo of Fig.~\ref{fig:translational}b: in the standard forward pass, the opening 20 tokens have a rapid decrease in code length, whereas a fixed target token at position 4097 is already outside of this opening regime and exhibits a gradual, power-law decay similar to C4 or the end of Wikipedia articles. 

Finally, as a control, we examine alternative protocols for choosing the exact starting character; see Appendix~\ref{sec:corpora} for details.  In Figure~\ref{fig:starting_place}, we compute $L(N)$ for strings from the C4 corpus where the string is  chosen to start with a random character throughout the document, the beginning of a random word, the beginning of a random sentence, or the true document start; in each case, random means chosen uniformly excluding any choice within 4096 tokens of the end of the document.  
The distinction between starting with a random character and a random word is erased after the average length of about 2 words, whereas starting with a random character yields a higher code length initially because of the unusual broken word tokens. As we expect intuitively, these two curves then converge with the sentence-start curve after about one complete sentence. Notably, starting at the beginning of a document initially has higher code length than starting at the beginning of a randomly chosen sentence. While most documents in C4 start at the beginning of a sentence, some start with numerals or distinct phrases that are more idiosyncratic than typical sentence openings such as ``However, \dots'' and ``The \dots''. Despite the higher code length opening, the $L(N)$ for the document start decreases more rapidly, eventually dipping below the sentence start after about 30 characters; this quantifies the intuition that openings are structured to provide useful context that informs what follows. The differences between the document start and the sentence start are negligible after the mean length of 2 paragraphs. While these differences are quantifiable, they are relatively small perturbations to the overall power-law structure seen above.

\begin{figure}[tbp]
    \centering
    \includegraphics[width=\columnwidth]{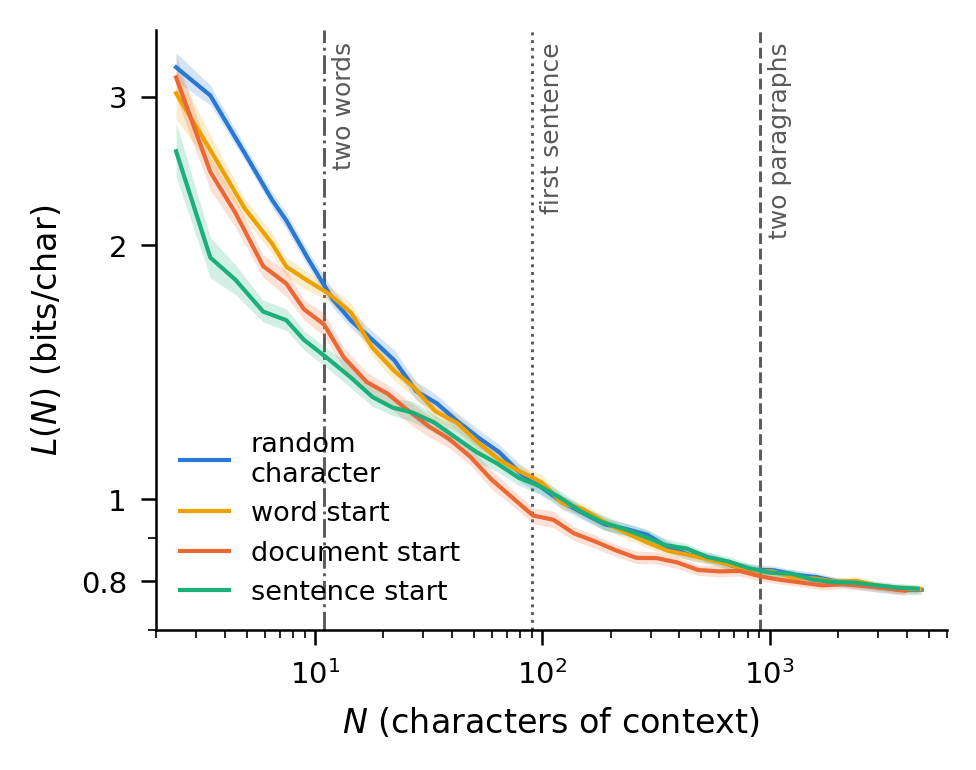}
    \caption{ {\bf Comparison of protocols for choosing starting character.} The code length $L(N)$ curves for four different protocols for choosing the starting token (see text for description). The model is OLMo-2-1B on the C4 corpus. The average is over $\approx2000$ strings per condition, and the shaded bands represent 95\% confidence intervals over 200 bootstrap samples. The vertical dashed lines represent the average length of two complete words, one sentence, and two complete paragraphs throughout the corpus. 
    }
    \label{fig:starting_place}
\end{figure}

\section{Scrambling Analysis}

\subsection{Scrambling and stitching}

\begin{figure*}[tbp]
    \centering
\includegraphics[width=0.8\textwidth]{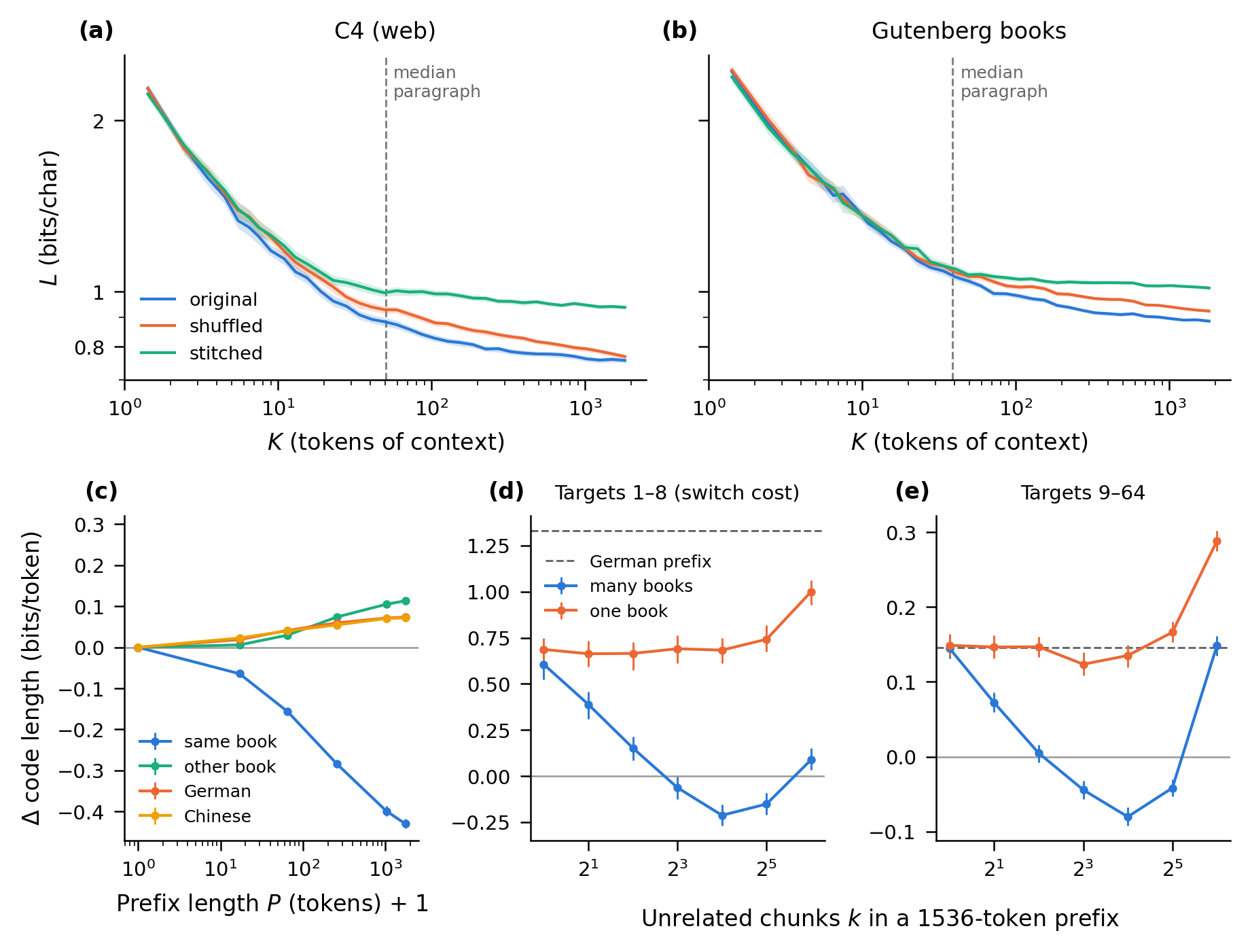}
    \caption{
    {\bf Scrambling and stitching experiments.}~(a-b) The code length $L(K)$ for three variations of the C4 and Gutenberg books corpora: unaltered documents (original), documents whose paragraphs have been randomly reordered (shuffled), and texts composed of random paragraphs across documents (stitched). Each curve is an average over $\approx 2000$ documents, with shaded bands representing 95\% confidence intervals over 200 bootstrap samples. (c) We measure the average code length between tokens 17 and 256 of a 256-token target chunk of Gutenberg prose. The target paragraph is prefixed by context of various lengths $P$ of either the same book, another book from the Gutenberg collection, German or Chinese Wikipedia. We report the change in code length relative to no prefix. Each curve represents an average of 1000 distinct prefix and target paragraph combinations. (d-e) A 64-token target paragraph is preceded by a 1536 token prefix composed of $k$ unrelated chunks. The $k$ unrelated chunks are either from one book (distinct from the book containing the target paragraph) or from many books (all distinct from the book containing the target paragraph). We measure the change in the average code length of the first 8 (d) or final 56 (e) tokens in the target paragraph relative to no prefix. The horizontal dashed line represents a German prefix composed of a single chunk. Averages are over $\approx 1000$ different target paragraphs and prefixes, and error bars represent 95\% confidence intervals over 200 bootstrap samples. 
    }
    \label{fig:stitching_scrambling}
\end{figure*} 

The continuous decrease in $L(N)$ observed across genres captures the intuition that prior context informs the model's predictions about what comes next. Exactly where does the information come from? Can we modify this decrease by providing obscured or irrelevant context? In Figure~\ref{fig:stitching_scrambling}a-b we perform an experiment to address these issues. We compute $L(N)$ for segments of either (a) C4 text or (b) Gutenberg books. We compute $L(N)$ either on the original text, or on segments in which the paragraphs have been ``shuffled'' within a single document, or ``stitched'', having been drawn randomly across documents within the same corpus. As expected, the natural continuous text is most predictable, featuring the lowest $L(N)$. After the median first paragraph, $L(N)$ for the shuffled text is notably higher than for the natural text, but after several paragraphs is actually decreasing faster than for the natural text and nearly converging with the natural text at the full context length of 2000 tokens. This suggests that either the model can use the expectation of abrupt changes across paragraphs and/or that the necessary information to make future predictions is independent of paragraph order once several paragraphs have been provided. For the stitched paragraphs, one may expect the slope beyond the first paragraph to vanish, because a paragraph from an unrelated document tells one very little about what comes next in the current paragraph. Instead, there is still a small but nonzero decrease: the model is still extracting something useful from unrelated paragraphs. 

To probe why the code length continues to decrease, we performed additional control experiments, which yielded a surprising result.  
The model used here, OLMo-2-1B, has been trained primarily on English, but also on text from other languages. So, our initial hypothesis was that the continued decrease in $L(N)$ observed for the stitched control is due to adaptation to either English, or more specifically, to the corpus of Gutenberg books (primarily 19th-century prose). 
To test this hypothesis, we perform the following experiment. 
We first take a 256-token chunk near the end of a Gutenberg book, and we compute the average code length, excluding the first 16 tokens, 
\begin{equation}
\bar L = \frac1{240}\sum_{K=16}^{255} L(K).
\end{equation}
We then prefix context of various lengths from either the same English book, a different English book, German Wikipedia, or Chinese Wikipedia, and measure the resulting increase or decrease in the code length of the measured segment. We average over 1000 realizations at each context length, with results shown in Fig.~\ref{fig:stitching_scrambling}c. As expected, the code length decreases when context from the same book is provided. Also as expected, German and Chinese prefixes modestly increase the change in code length. The surprise is that English text from an unrelated Gutenberg book does not decrease the code length, but rather increases it, more so than the Chinese or German contexts, presumably because the model attempts to use the English context. These results imply that the continued decrease seen in the stitching curves in panel (b) arises from an effect other than generic corpus adaptation. 

A second hypothesis is that the continued decrease in panel (b) is associated with adaptation to frequent switching. To test this, we take the first 64 tokens from a target paragraph in a Gutenberg book, and separately measure the average code length for tokens 1-8 and 9-64. We measure the code length either with no prefix, a 1536-token German prefix, or a 1536-token English prefix. The English prefix is composed of $k$ independent chunks either from a single book (different from the book containing the target passage) or unrelated books (all different from the book containing the target passage).  Figure~\ref{fig:stitching_scrambling}d-e shows the change in the average code length/token of the first 8 (d), and final 56 (e) tokens. 

Consistent with panel (c), if only one chunk is provided, there is an increase in code length relative to no prefix. For the first 8 tokens, this increase in code length is higher for German text, consistent with the notion of a switching cost when the language abruptly changes, but for the final 56 tokens, the increase is roughly equal, regardless of the language of the prefix. Prefixing with scrambled chunks from within a single book has essentially no additional effect on the code length until there are $2^5$ chunks, at which point the individual chunks are typically sub-paragraph fragments. Interestingly, when the chunks are drawn from unrelated books, increasing the number of chunks decreases the code length, even below having no prefix whatsoever, consistent with the continued decrease in paragraph stitching in panels a-b. This implies that topic switches are actually required for continued decrease in the code length; either the model is adapting to the switching itself, or it needs several independent examples from a genre in order to extract useful information for predictions on a subsequent independent example.   

\begin{figure*}[tbp]
    \centering
    \includegraphics[width=\linewidth]{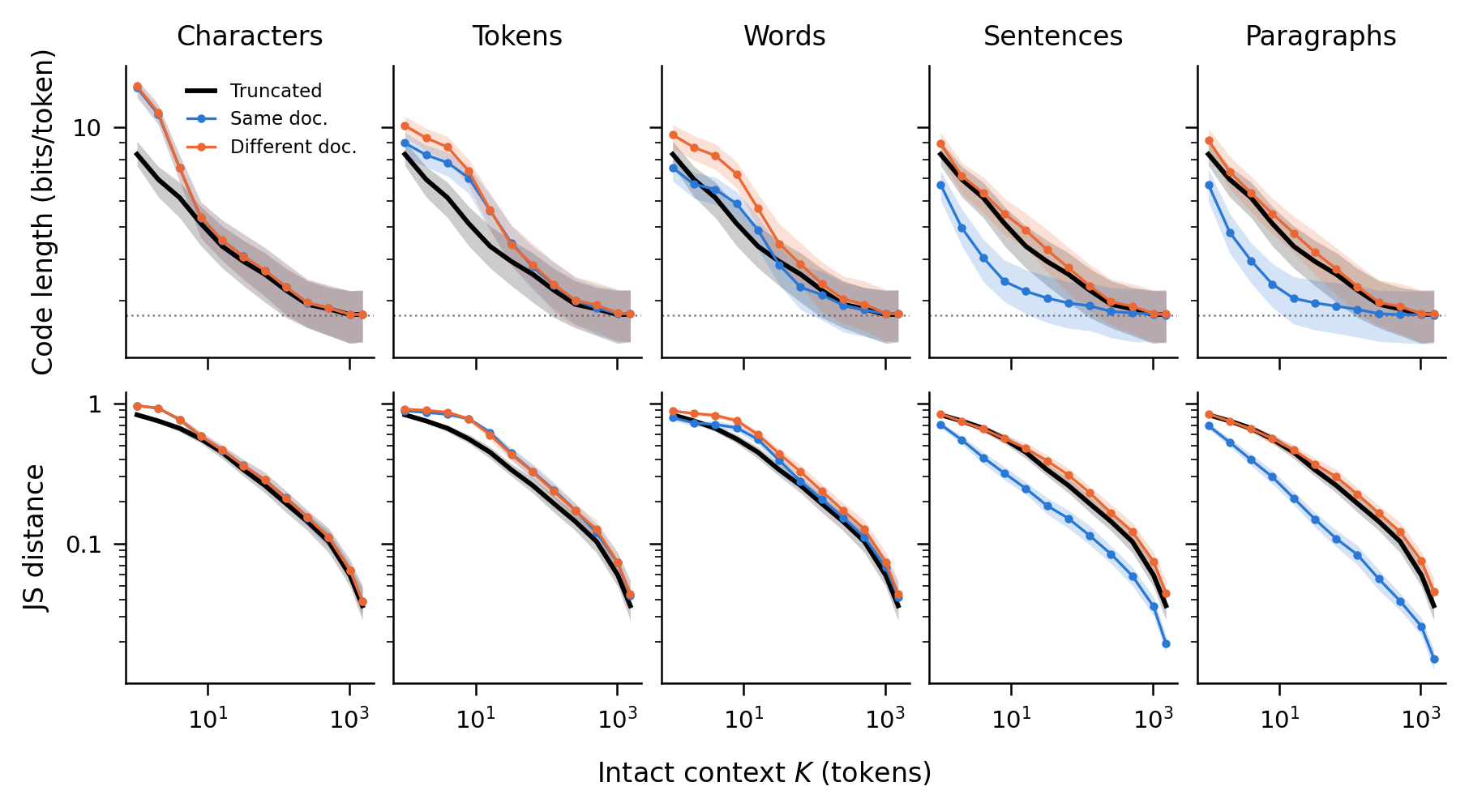}
    \caption{
    {\bf Anatomy of target tokens under scrambling.} (top) A target token is fixed and preceding context is added. Each curve represents a fixed target token in which true context has been added up to the $K$th token, after which the context is either truncated (black) or filled with $4096-K$ tokens of scrambled context within the original context (blue) or from a distinct document (orange). Context is scrambled at different semantic levels, including characters, tokens, words, sentences, and paragraphs. (bottom) Same setup, but measuring the Jensen-Shannon distance between the model prediction with intact context $K$ and the model prediction with full intact context at $K_\mathrm{max}=4096$. Averages use 180 target tokens with 2 scrambling seeds each; shaded bands represent 95\% confidence intervals over 200 bootstrap resamples. The model used is OLMo-2-1B.  
    }
    \label{fig:anatomy}
\end{figure*}

\subsection{Anatomy of finer-scale scrambling}

In Figure~\ref{fig:anatomy} we investigate scrambling at finer scales.  
We fix a target token $t_0$ and add preceding context $t_\mathrm{context}$. The preceding context consists either of $K$ tokens from the target token's true context (black), or from a synthetic context in which $K_\mathrm{max} = 4096$ tokens are provided, but only the preceding $K$ come from the original context, and the remaining $K_\mathrm{max} - K$ tokens are the result of scrambling either within the original context or from a 4096 token segment of an unrelated book. The scrambling takes place either at the level of characters, tokens, words, sentences or paragraphs. In the top panel, we measure the code length $\ell(t_0; t_\mathrm{context})$ and in the bottom panel, we measure the Jensen-Shannon distance (square root of the Jensen-Shannon divergence) between the prediction given the synthetic context $P_\theta(t_0 \mid t_\mathrm{context})$ and full context $P_\theta(t_0 \mid t_{-K_\mathrm{max} \cdots -1})$. The Jensen-Shannon divergence between probability distributions $p$ and $q$ is given by 
\begin{align} 
\mathrm{JSD}(p \| q) &= \frac{1}{2} D_{\mathrm{KL}} \left( p \; \middle\| \;  \frac{p+q}{2} \right) + \frac{1}{2} D_{\mathrm{KL}} \left( q \; \middle\| \; \frac{p+q}{2} \right) 
\end{align}
and is a measure of distance between two distributions that ranges between 0 and 1, with zero indicating perfect agreement, and 1 indicating disjoint support. In both the top and the bottom panels, we average over 180 target tokens with 2 instantiations of scrambling at each level.

One main observation is that the order of sentences or paragraphs makes relatively little difference, so long as at least one sentence (or paragraph) immediately preceding the target token is provided and the shuffled sentences come from the original context.  In contrast, sentences or paragraphs from a second document are effectively ignored as if the context had simply been truncated. Results for words and tokens are similar: after about 50 tokens, scrambled words or tokens from a different document are mostly ignored, whereas scrambled words or tokens from the original context are still slightly useful in refining the prediction. At the character level, so long as about 5 tokens of original context are provided, the scrambled characters are essentially ignored by the model. There is little difference between using characters from the original or different document, while the distinction is noticeable at the level of tokens and words.

\section{Behavior over training}
\label{sec:training}

\subsection{Pre-training}

\begin{figure*}[t]
    \centering
    \includegraphics[width=0.7\textwidth]{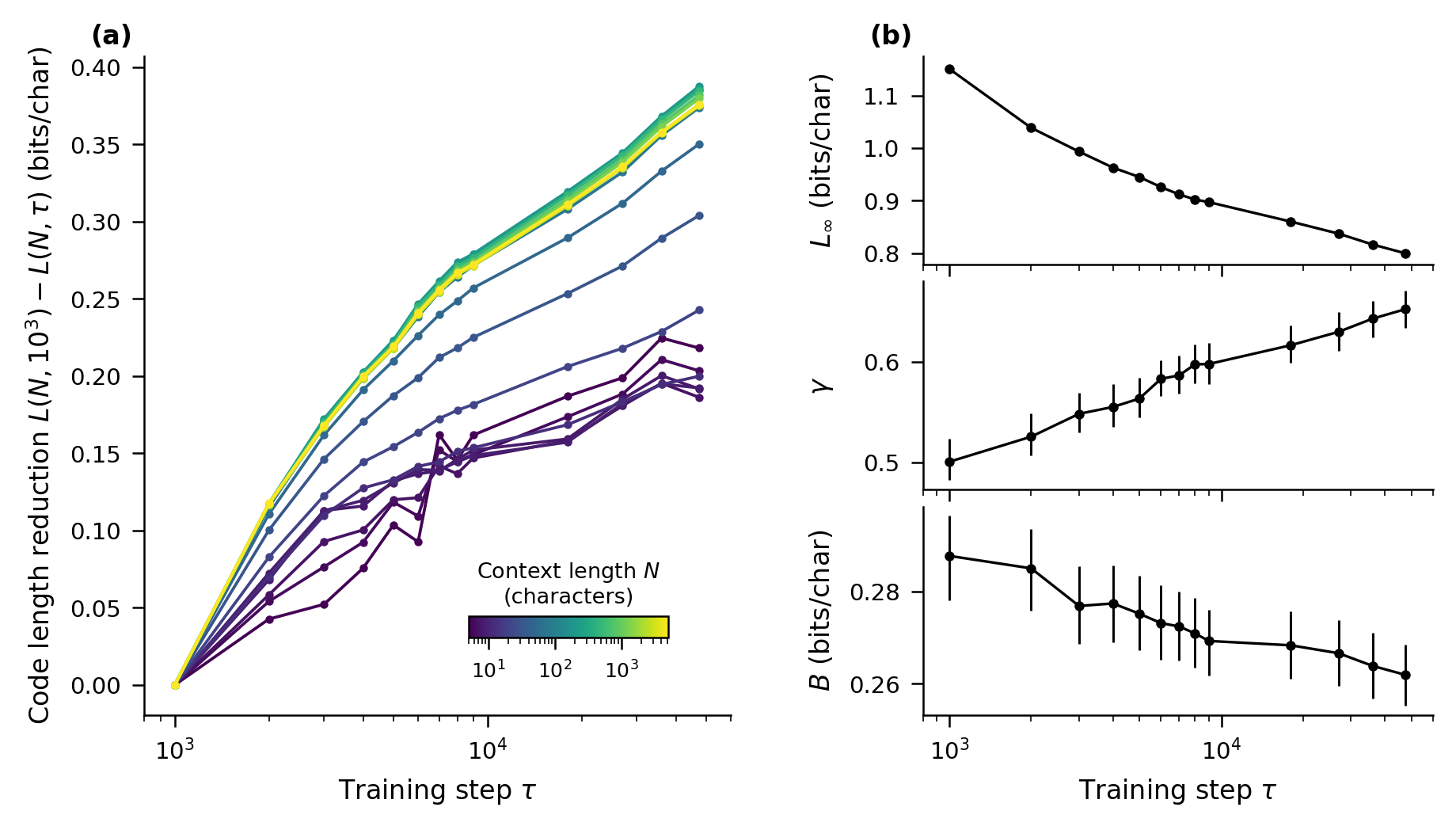}
    \caption{ {\bf Code length over training.} (a) Code length reduction $L(N, 10^3) - L(N,\tau)$ as a function of training step $\tau$ for our DCLM-1.7B model over pre-training. The color represents context length, $N$. (b) The power-law-plus-floor fit as a function of training time. The fit conventions match those in Fig.~\ref{fig:parameter_fits}. Calculations use 15437 strings from C4 data. 
    }
    \label{fig:training}
\end{figure*}

So far we have focused on $L(N)$ for fully trained models. For the model we trained ourselves (DCLM-1.7B), we have access to the training checkpoints, so we can investigate how the model evolves over training. Figure~4 in our companion manuscript \citep{scheibner2025large} shows $L(N,\tau)$ evaluated on C4 data at sequential training checkpoints. At the earliest saved checkpoint, step 1000, $L(N)$ has already assumed its characteristic power-law-plus-floor shape, and decreases roughly uniformly across characters.  In Fig.~\ref{fig:training}a, we show a different view, plotting the \textit{reduction} in code length after step 1000, $L(N,10^3)-L(N,\tau)$. For about the first $30$ tokens, the decrease in code length is modest, meaning that for very short contexts, training beyond 1000 time steps had comparatively modest improvement. After roughly the first 30 characters, the decrease is approximately uniform across context length $N\gtrsim 30$, although interestingly peaking slightly at intermediate context lengths $N=10^2$ to $10^3$. In Fig.~\ref{fig:training}b, we plot the best-fit power-law parameters over training time. As expected from the cross-entropy loss training objective, there is a systematic decrease in $L_\infty$. This is accompanied by a slow, small but systematic rise in the exponent $\gamma$, which agrees with the observation in panel (a) that the maximal decrease occurs for intermediate context lengths. The values of $\gamma$ over training are comparable with the spread across models and genres in Fig.~\ref{fig:parameter_fits}. The increase in $\gamma$ over training is consistent in trend with the increase in $\gamma$ between 1-8B parameter models and the 70B parameter model.

\subsection{Post-training} 

\begin{figure*}[tbp]
    \centering
    \includegraphics[width=0.75\textwidth]{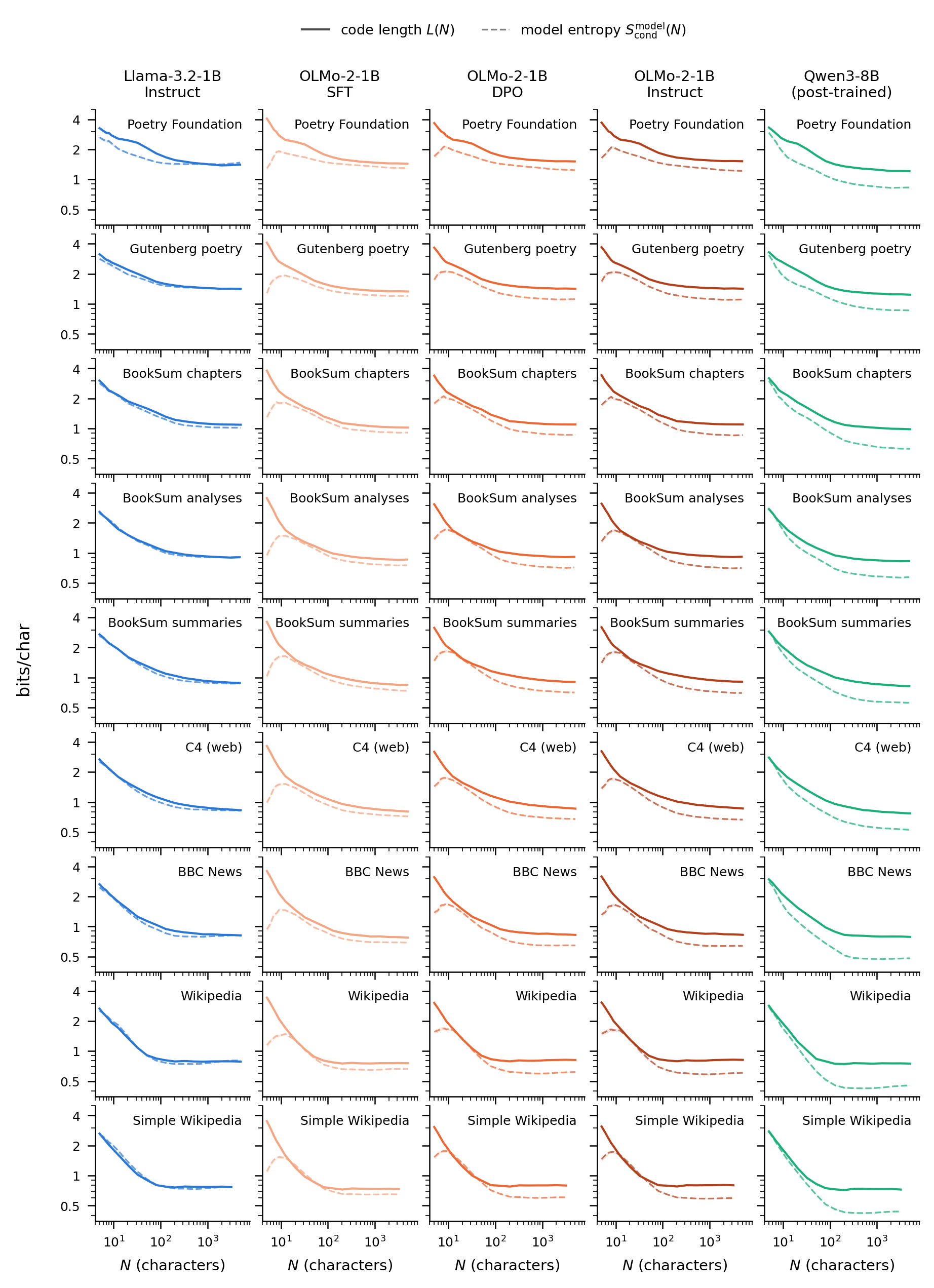}
    \caption{ {\bf Conditional entropy and code length with post-trained models.} The code length $L(N)$ (solid) and model conditional entropy $S_\mathrm{cond}^\mathrm{model}(N)$ (dashed) are computed for post-trained versions of Llama-3.2-1B, OLMo-2-1B, and Qwen3-8B. Calculations use 2000 strings per genre, and shaded bands are 95\% confidence intervals over 200 bootstrap samples.}
    \label{fig:post_training}
\end{figure*}

So far our analysis has  focused on pre-trained models, i.e., models trained to minimize cross-entropy loss [Eq.~(\ref{eq:cel})] or distilled from larger models that were trained on cross-entropy loss (Llama-3.2-1B). 
For the three open source models we evaluate, post-trained versions are available. These include Llama-3.2-1B-Instruct, OLMo-2-1B-SFT (supervised fine tuning), OLMo-2-1B-DPO (direct preference optimization), OLMo-2-1B-Instruct (instruction fine tuning), and Qwen3-8B.  In Figure~\ref{fig:post_training} we show the code length $L(N)$ and model conditional entropy $S_\mathrm{cond}^\mathrm{model}(N)$ across post-trained models and genres. This should be compared to Fig.~A1 in our companion paper~\citep{scheibner2025large} which shows the comparison between $L(N)$ and $S_\mathrm{cond}^\mathrm{model}(N)$ across base models and genres. For the base models, aside from initial transients, $S_\mathrm{cond}^\mathrm{model}(N)$ and $L(N)$ are generally close in value. Here we observe that post training systematically widens the gap. This implies that the post-trained models, while more desirable for chatbot-style interactions, are ``over confident'' in their predictions relative to natural language. 

\section{Direct measures of correlation}
\label{sec:MI}

\subsection{Measurement of mutual information}

\begin{figure*}[t]
    \centering
    \includegraphics[width=0.8 \textwidth]{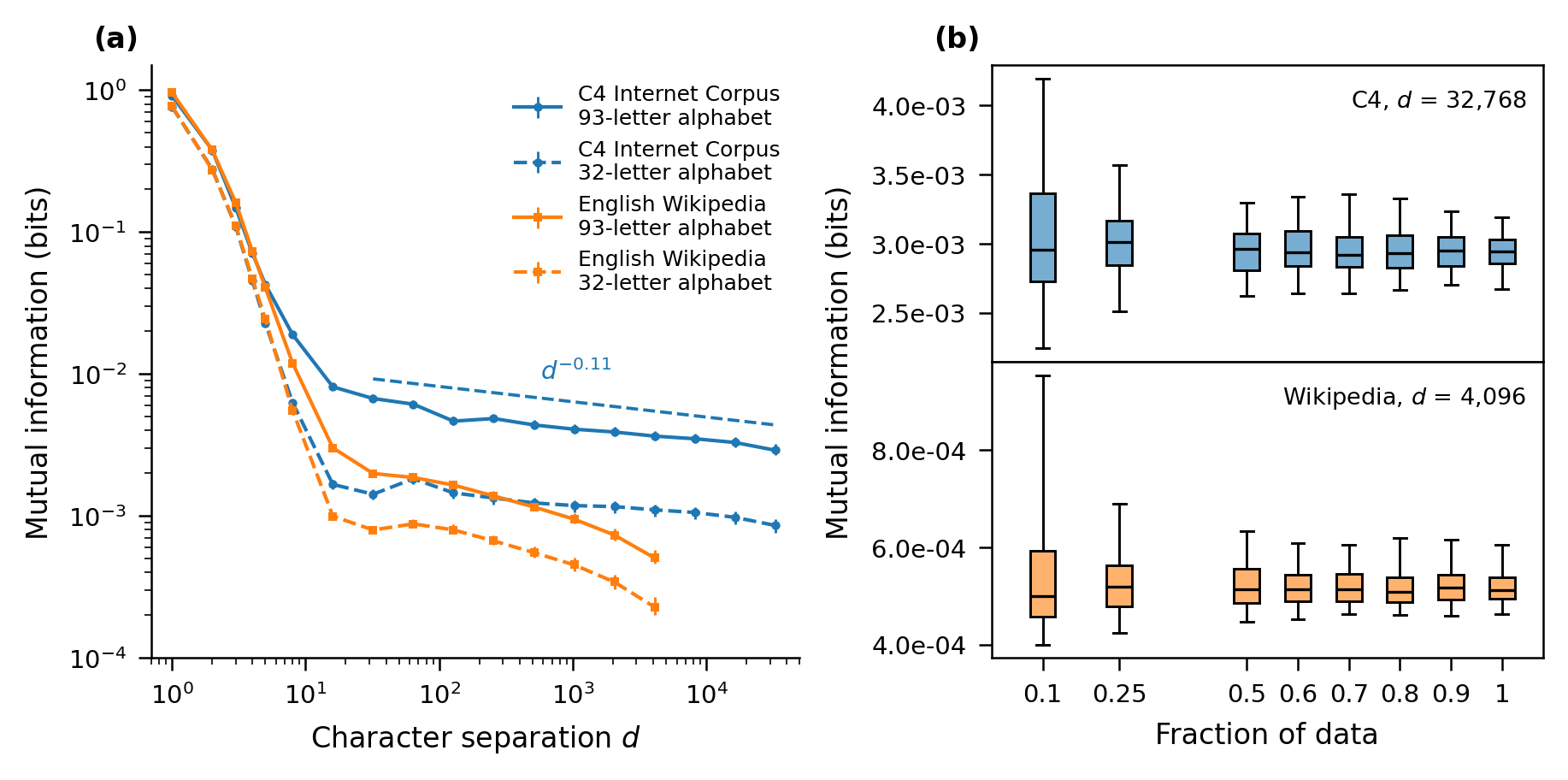}
    \caption{ {\bf Measurements of mutual information between characters.} (a) The mutual information as a function of separation $d$ over a 93 letter alphabet and a reduced 32 letter alphabet for C4 data and English Wikipedia. Error bars are 95\% confidence intervals over 200 resamples of blocks of text (see text). (b) Box and whisker plots with median, quartiles, and 95\% confidence intervals computed from 200 reduced-size bootstrap samples. These plots represent the mutual information at the largest separation for each corpus ($d=32768$ for C4 and $d=4096$ for Wikipedia).}
    \label{fig:MI}
\end{figure*}

The continued slow decrease in code length or conditional entropy with longer contexts implies the existence of correlations over long distances.  For large enough corpora we can measure these correlations directly, independent of any model, by estimating the mutual information between characters separated by $d$. As shown in Fig.~\ref{fig:MI}a, we perform this analysis for English Wikipedia and the C4 internet corpus. Across both genres, we observe a two-stage behavior.   There is a pronounced decay of correlations over the first $5-10$ characters, but residual correlations persist between characters separated by $d\sim 10^4$. For C4, the large-$d$ behavior is consistent with $d^{-\alpha}$ with $\alpha \approx 0.11$ over at least two decades. For Wikipedia, the mutual information is smaller and decays more abruptly beyond $d\sim 10^3$. As discussed below, the biases and uncertainties are quite small even at the longest separations. The volume of data we use here is only a fraction of the data that these models were trained on, which suggests that these models are not data limited in their ability to extract correlations. We emphasize that what we see in Fig.~\ref{fig:MI} is computed from the texts alone, with no reference to the models.

To compare with earlier work that used a reduced alphabet \cite{Ebeling+Poschel_1994}, we repeat the analysis with 32 symbols: capitals are mapped to lower case, digits to \#, and all punctuation other than ,.() to a space. The data-processing inequality guarantees that the reduced-alphabet mutual information is smaller, and the difference is the sum of two non-negative conditional mutual informations. As Fig.~\ref{fig:MI} shows, the reduction lowers $I(d)$ but leaves the large-$d$ exponent nearly unchanged. We also note that previous analyses of the mutual information of English Wikipedia~\cite{lin_critical_2017} reported only a single power-law decay. Interestingly, their analysis was on a text that included the surrounding HTML, which dominates the statistics. 

\subsection{Details of error estimation}

Estimates of mutual information are notoriously difficult.
For each corpus, we begin by building the joint distribution matrix:
\begin{equation}
Q_d(c,c') = \langle \delta_{c,c_n}\delta_{c',c_{n+d}}\rangle_{\rm data},
\end{equation}
where $c_n$ is the $n$th character in a string, and $c$ and $c'$ range over the 93 letter alphabet given in Appendix~\ref{sec:corpora}. 
We estimate the mutual information as 
\begin{equation}
I(d) = \hat H[ Q_d(c)] + \hat H[ Q_d (c')] - \hat H [ Q_d(c, c') ],
\end{equation}
where $Q_d(c)$ and $Q_d(c')$ are marginals and $\hat H$ is the Grassberger estimator \cite{grassberger_entropy_2008},
\begin{equation}
\hat H = \log_2 N_{\rm tot} - \frac{1}{N_{\rm tot} \ln 2}\sum_{i=1}^{M} n_i  \varphi(n_i), 
\end{equation} 
where $\varphi$ is the digamma function, $n_i$ is the count in state $i$, $N_{\rm tot}=\sum_{i} n_i$, and $M = 93$ for the marginals and $M= 93^2$ for the joint distribution.

To assemble the empirical joint distribution $Q_d (c, c')$, strings from each corpus are broken into segments of length $N_c$. 
We include only strings that are longer than $N_c$ and require that these strings contain  only characters from the 93-letter alphabet. Within each segment, all pairs $(c_{n},c_{n+d})$ with $n=1,\dots,N_c-d$ contribute to the joint distribution. 
For English Wikipedia we use $N_c=5000$ characters and all segments of each string; for C4 we use $N_c=37000$ characters and only the first segment.
For the purposes of error estimation the distribution is  assembled from $N_b$ blocks, each containing the joint distribution from $N_s$ strings: $N_b = 40405$ blocks of $N_s = 20$ strings for English Wikipedia, and $N_b= 1684$ blocks of $N_s=50$ strings for C4. To estimate variance, we resample blocks with replacement 200 times. To assess finite-sample bias, we also resample $f N_b$ blocks with $0 < f \le 1$. Figure~\ref{fig:MI}b shows that, even at the largest separations, where the information is smallest, bootstrap variance dominates over any trend with sample size. Indeed, a generous upper bound on the systematic error of naive estimates with vocabulary size $M=93$ is of order $M^2/N_{\rm tot}$~\cite{Bialek_2012}. With $N_{\rm tot} \sim 10^9$, this is about $10^{-5}$ bits,  well below the estimated mutual information.

\section{Discussion}
\label{sec:discussion}
We have used open source LLMs and a 1.7B parameter LLM that we trained ourselves to probe the correlation structure of language. Across models and genres, the code length decays with context length approximately as a power-law-plus-floor, with the floor $L_\infty$ varying strongly across genres, while the exponent $\gamma$ depends less strongly on genre. We find that the opening of article-based sources, like BBC news articles and Wikipedia articles, has a distinctive form, but that text within the bulk of Wikipedia articles displays the more typical power-law-plus-floor decay.  

Our measurements connect to proposed minimal models of language.  Finite-state models predict an exponential tail in both $L(N)$ and $I(d)$, neither of which is observed in our data.   
Finite-parameter latent models predict a power-law-plus-floor decay with $\gamma=1$, while Hilberg's conjecture was that $\gamma = 1/2$ and $S_\infty = 0$; again both of these are excluded by the data.  What remains are models in which observing longer and longer contexts uncovers more and more structure, rather than just providing more precise estimates of some finite number of parameters or latent variables \cite{Bialek+al_2001}.
We find that $\gamma  =  0.61 -0.96$ for genres well approximated by the power-law-plus-floor form, 
and $L_\infty$ is well above $0$, ranging from $0.63$ to $1.43$ bits/char depending on genre. We caution that code length is an upper bound on the true conditional entropy of text, and the KL-divergence term between the model and true distribution may have nontrivial $N$-dependence. A glimpse into a closer approximation of natural English is given by evaluating a larger 70B parameter model, which reduces $L_\infty$ to $0.55$ bits/char and increases the exponent to $\gamma=0.89$ on C4 data; while this suggests that the $\mathcal{E} (N)$ term is non-negligible, it is consistent with an $S_\mathrm{cond}^\mathrm{true}(N)$ that continues to decrease at large $N$.

\begin{acknowledgments}
We thank K Krishnamurthy, G Reddy, DJ Schwab, M Tsodyks, and W Zhong for helpful discussions.  WB especially thanks MP Brenner, O Kimchi, FC Pereira, and the late N Tishby for conversations long ago that helped shape these questions.  This work was supported in part by the National Science Foundation through a Graduate Research Fellowship to LMS (DGE--2039656) and Grant PHY--2514941, and by the Simons Foundation.
CS acknowledges support from Princeton University through the Center for the Physics of Biological Function and the Princeton Center for Theoretical Science. This work used the ACES cluster at Texas A{\&}M University through allocation CIS250478 from the Advanced Cyberinfrastructure Coordination Ecosystem: Services \& Support (ACCESS) program, which is supported by U.S. National Science Foundation grants \#2138259, \#2138286, \#2138307, \#2137603, and \#2138296, which was awarded as a part of the NSF Artificial and Natural Intelligence Institute. This work also used the Princeton Language and Intelligence computational resources.
\end{acknowledgments}

\appendix

\section{Details on corpora and models}
\label{sec:modcorp}

\subsection{Corpora}
\label{sec:corpora}

We analyze nine corpora: the English Colossal Clean Crawled Corpus (C4) \citep{raffel2020exploring, dodge2021documenting}; English Wikipedia and Simple English Wikipedia \citep{wikidump}; BBC news articles, which are time-stamped and so allow tests on text published after the models' training cutoffs \citep{li2024latesteval}; narrative content, summaries, and analyses from BookSum \citep{kryscinski2022booksum}; the Gutenberg Poetry Corpus \citep{parrish_gutenberg_poetry_corpus}; and poems from the Poetry Foundation \citep{suayptalha_poetry_foundation_poems_hf}. In Section~\ref{sec:translational} we also use a cleaned collection of prose books from Project Gutenberg~\citep{gutenberg_clean_en}.

Scraping the internet produces a wide diversity of material, including segments that are not English text. We restrict our analysis to strings that contain only characters from a standard set: the 92 most common characters in C4, plus the carriage return $\setminus$r, which commonly appears in poetry. The resulting 93 characters are
\begin{quote}
\texttt{$\setminus$r$\setminus$n\ !"\#\$\%\&'()*$+$,$-$./:;?–—‘’“”…[]\_}

\texttt{0123456789}

\texttt{ABCDEFGHIJKLMNOPQRSTUVWXYZ}

\texttt{abcdefghijklmnopqrstuvwxyz}
\end{quote}

For the code-length measurements across corpora and models  we split each string into segments of at most 15000 characters and retain the longest 2000 segments. To randomize the starting point, the first $B$ characters of each segment are removed, with $0< B < 100$ chosen independently for each segment. Segments are then tokenized to a maximum of 2000 tokens. For C4 we use a 3-file subset of the 1024-file dataset, and for English Wikipedia a 100000-article subset; for the other corpora we use the full corpus.

\subsection{Models}
\label{sec:models}

We compare several models in the hope of uncovering properties of language rather than of any particular model. Here, we focus on decoder-only causal transformer LLMs~\citep{vaswani2017attention}. All models have alternating layers of attention blocks and MLPs, with either multi-head attention (OLMo and DCLM models) or grouped-query attention (Llama and Qwen models).

{\bf Llama-3.1-70B: Base.} 
This model is a base model (pre-trained only) released by Meta in 2024. It was pre-trained on $\sim15$ trillion tokens of publicly available data from December 2023 or earlier \cite{grattafiori2024llama3herdmodels}. The model has 70 billion parameters, uses grouped-query attention (GQA), and has a context length of 128000 tokens.
\smallskip

{\bf Llama-3.2-1B: Base and Instruct.}
These models were released in 2024 by Meta. They reuse the architecture of Llama-3.1, and were released 2 months after the release of 3.1. They were pre-trained on up to 9 trillion multilingual tokens with a knowledge cutoff of December 2023 \cite{grattafiori2024llama3herdmodels}. The model has 1.23 billion parameters and uses grouped-query attention (GQA) with a context length of 128000 tokens. Logits from Llama-3.1-8B and 70B were used as token-level targets during pre-training. The base version of the model was post-trained into a chat model via supervised fine tuning (SFT), rejection sampling (RS), and direct preference optimization (DPO). Following the convention of the Hugging Face model names, the base model is called ``Llama-3.2-1B'' in this paper, and the instruction fine tuned model is called ``Llama-3.2-1B-Instruct''.

{\bf OLMo-2-1B: Base, SFT, DPO, Instruct.}
OLMo 2 was released in 2025 by the Allen Institute for AI. It was pre-trained on 4 trillion tokens with a knowledge cutoff in December 2023 \cite{olmo20242olmo2furious}, using the OLMo-mix-1124 dataset followed by mid-training on Dolmino-mix-1124. The architecture has 1 billion parameters across 16 layers, with model dimension 2048 and 16 attention heads, and supports a context length of 4096 tokens. We use the base model after pre- and mid-training, and we also compare with the three instruction-tuned checkpoints, which first underwent supervised fine tuning (SFT), then direct preference optimization (DPO), and finally reinforcement learning with verifiable rewards (Instruct).

{\bf Qwen3-8B: Base and Post-trained.}
These models were released in 2025 by Alibaba. They were pre-trained on 36 trillion multilingual tokens with an unreported knowledge cutoff, probably in 2024 \cite{qwen3technicalreport}. The model has 8.2 billion parameters in 36 layers, with GQA using 32 query heads and 8 key-value heads, and a native context length of 32768 tokens. The base model's Hugging Face name is ``Qwen3-8B-Base'', while the post-trained model's name is simply ``Qwen3-8B''. In this paper, we follow the Hugging Face name conventions. The post-trained model was trained by strong-to-weak distillation from Qwen3-32B or Qwen3-235B-A22B, in an off-policy phase followed by an on-policy phase.

{\bf DCLM-1.7B.}
This is a model we trained ourselves, following the recipe for a 1B model in the DCLM~\cite{li2024datacomplm} repository~\cite{Mlfoundations}. We perform only basic pre-training on 28B tokens, with no post-training. The training data are ``\texttt{global-shard\_03\_of\_10/local-shard\_1\_of\_10}'' from DCLM-baseline, a filtered subset of C4 with a knowledge cutoff of 2022. We tokenize and shuffle the data with DCLM's Rust code and the EleutherAI gpt-neox-20b tokenizer \cite{black2022gptneox}, giving sequences of 2048 tokens. The model is an adaptation of the Transformer \cite{vaswani2017attention} in NanoGPT \cite{nanogpt}, with 24 layers, 16 attention heads with QK-norm \cite{henry2020query}, model dimension 2048, and absolute positional embeddings that impose a maximum context of 2048 tokens. We trained with seed 1337 for both weight initialization and data shuffling, a batch size of 6 with 48 gradient-accumulation steps, for 47471 steps on 8 H100 GPUs (about 30 hours per GPU). We used AdamW \cite{loshchilov2017decoupled} with default hyperparameters, a cross-entropy loss with z-loss coefficient $10^{-4}$, weight decay 0.033, and a cosine learning-rate schedule with 5000 linear warm-up steps, maximum rate $3\times 10^{-3}$ and minimum rate $3\times 10^{-4}$. Intermediate checkpoints are saved every 1000 steps and used in Sec.~\ref{sec:training}.

\begin{table}[tbhp]
\centering
\resizebox{\linewidth}{!}{
\begin{tabular}{|l|c|c|c|c|}
\hline
 \textbf{Dataset}           &  \textbf{OLMo-2-1B} &  \textbf{Llama-3.2-1B} & \textbf{DCLM-1.7B} &  \textbf{Qwen3-8B} \\
\hline
Poetry Foundation Poems     & 4.16 & 4.16&3.75 & 4.16 \\
Gutenberg Poetry Corpus     & 3.93 & 3.92&3.59 & 3.92 \\
BookSum Chapters           & 4.03 & 4.03&3.96 & 4.00\\
BookSum Analyses          & 4.70 & 4.70&4.64 & 4.70 \\
BookSum Summaries         & 4.48 & 4.48&4.41 & 4.48 \\
C4 Internet Corpus          & 4.79 & 4.79&4.65 & 4.72 \\
BBC News Articles           & 4.73 & 4.75&4.55 & 4.67 \\
English Wikipedia           & 4.61 & 4.61&4.54 & 4.46 \\
Simple English Wikipedia    & 4.44 & 4.44&4.32 & 4.30 \\
\hline
\end{tabular}}
\caption{Average number of characters per token, $N/K$, for all combinations of models and corpora.}
\label{tab:KtoN}
\end{table}

\end{document}